\documentclass[nocopyright]{cimento}

\usepackage{tikz}
\usepackage{dcolumn}
\usepackage[compress]{cite}
\usepackage{slashed}
\usepackage{mathtools}
\usepackage[compat=1.1.0]{tikz-feynman}
\tikzset{graviton/.style={decorate, decoration={snake, amplitude=.6mm, segment length=1.5mm, pre length=.3mm, post length=.3mm}, double}}
\usepackage{xcolor}
\xdefinecolor{redviolet}{RGB}{228,38,207}
\definecolor{pastelgreen}{RGB}{210, 245, 210}
\definecolor{2gFSR}{RGB}{117,20,124}
\definecolor{2gFSRlight}{RGB}{210,179,213}
\definecolor{2gISR}{RGB}{55,126,33}
\definecolor{2gISRlight}{RGB}{185,215,181}
\definecolor{1gISR}{RGB}{202,102,39}
\definecolor{1gISRlight}{RGB}{237,208,182}
\definecolor{blueblob}{HTML}{4C72B0}
\xdefinecolor{brickred}{RGB}{220,60,66}
\xdefinecolor{bluscuro}{RGB}{51,51,179}
\newcommand{\rmd}{{\rm d}}
\title{Radiative processes at NLOPS
accuracy in $e^+e^-$ collisions at flavour
factories\thanks{IFAE 2026 -- ``Intensity Frontier'' session.}}
\author{Marco Ghilardi\from{ins:x}\from{ins:y}\ETC}
 
\instlist{ \inst{ins:x} Dipartimento di Fisica “Alessandro Volta”, Universit\`a di Pavia - Via A. Bassi 6, 27100
Pavia, Italy
\inst{ins:y} INFN, Sezione di Pavia - Via A. Bassi 6, 27100 Pavia, Italy}

\makeatletter
\renewcommand{\@makefirstoddhead}{{\small Accepted for publication in IL NUOVO CIMENTO}\hfil}
\makeatother

\begin{document}

\maketitle

\begin{abstract}
The pion form factor plays a central role in the evaluation of the hadronic vacuum polarization contribution to the muon anomalous magnetic moment through the standard dispersive approach based on low-energy hadronic cross sections. Its extraction from radiative-return measurements at flavour factories relies on Monte Carlo generators describing the processes $e^+e^- \to X^+X^-\gamma$ ($X=\pi,\mu$). Matching the experimental accuracy, whose declared target is at the per-mille level, requires the inclusion of next-to-leading-order corrections, multiple photon resummation, and structure-dependent corrections beyond the standard factorised approach for $\pi^+\pi^-\gamma$ production. To this end, we present an updated version of the Monte Carlo event generator \texttt{BabaYaga@NLO}, where exact next-to-leading-order corrections are matched with a Parton Shower, fully accounting for initial- and final-state radiation alongside their interference, and incorporating structure-dependent corrections within the Generalised Vector Meson Dominance framework for the hadronic channel.
\end{abstract}

\section{Introduction}
On the theoretical side, the most significant limitation in achieving precise Standard Model predictions for the muon anomalous magnetic moment $a_\mu$ arises from the leading-order hadronic vacuum polarization (HVP) contribution. The latter cannot be computed perturbatively, leaving two complementary approaches for its determination: the traditional data-driven dispersive method, based on $e^+e^- \to \text{hadrons}$ cross-section measurements~\cite{Jegerlehner:2009ry}, and lattice QCD calculations~\cite{Aliberti:2024fpq}. While recent lattice results have led to a revision of the Standard Model prediction~\cite{Aliberti:2024fpq} and currently indicate no significant tension with the experimental world average~\cite{MuonG-2:2021vqi,MuonG-2:2023dos,Muong-2:2025xyk}, important differences remain between lattice and dispersive determinations, giving rise to the so-called ``new muon $g-2$ puzzle''~\cite{Aoyama:2020ynm}. Resolving this discrepancy requires scrutinizing and further refining the data-driven approach, which relies on precise measurements of hadronic production in $e^+e^-$ annihilation. Among all channels, $e^+e^- \to \pi^+\pi^-$ is the most important, providing the dominant contribution to $a_\mu^{\text{HVP}}$ and the largest source of uncertainty of the theoretical prediction. Its accurate determination is directly related to the extraction of the time-like pion form factor $F_\pi(s)$, which encodes the non-perturbative structure of the pion. At flavour factories, two main experimental strategies are employed to measure the two-pion production cross section and the corresponding form factor: energy scan~\cite{CMD-3:2023alj,CMD-3:2023rfe,Achasov:2006vp,SND:2020nwa,CMD-2:2001ski,CMD-2:2005mvb,CMD-2:2006gxt,1989321} and radiative return~\cite{BaBar:2012bdw,BESIII:2015equ,KLOE:2004lnj,KLOE:2008fmq,KLOE:2010qei,KLOE:2012anl,KLOE-2:2016mgi,KLOE-2:2017fda}. The latter approach enables the measurement of hadronic cross sections by selecting events in which an initial-state lepton emits a hard photon prior to interaction. This emission reduces the effective centre-of-mass energy, allowing for a continuous energy scan while operating at a fixed nominal beam energy. Specifically for $e^+e^- \to \pi^+\pi^-\gamma$, this method allows the reconstruction of the $e^+e^- \to \pi^+\pi^-$ cross-section energy dependence by measuring the differential distribution as a function of the di-pion invariant mass $M_{\pi\pi}$, leading to the direct extraction of the pion form factor at $q^2 = M^2_{\pi\pi}$. However, the accurate measurement of $F_\pi(q^2)$ requires precise control of radiative effects in both $e^+e^- \to \pi^+\pi^-\gamma$ and $e^+e^- \to \mu^+\mu^-\gamma$, as the latter acts as a primary background and can also serve as an alternative normalization channel to luminosity. To this end, we provide state-of-the-art predictions with improved NLOPS accuracy by matching exact next-to-leading-order (NLO) corrections to a Parton Shower (PS) for the processes $e^+ e^- \to X^+ X^- \gamma$ ($X = \pi, \mu$). For pion pair production, we employ both the factorised approach ($F\times\text{sQED}$) and Generalised Vector Meson Dominance (GVMD) frameworks to evaluate how the modeling of the pion-photon interaction impacts radiative-return measurements. Our calculation is implemented in a new release of the Monte Carlo event generator \texttt{BabaYaga@NLO}, which is available for fully exclusive simulations and data analysis in radiative-return experiments.

\section{Perturbative Accuracy at NLOPS}
Achieving full NLOPS accuracy for $e^+e^- \to \mu^+\mu^-\gamma$ and $e^+e^- \to \pi^+\pi^-\gamma$~\cite{Budassi:2024whw,Budassi:2026lmr} relies on the exact matching of NLO corrections with the PS algorithm. This procedure enables fully exclusive event generation, incorporating both exact $\mathcal{O}(\alpha)$ corrections and the all-orders resummation of leading-logarithmic (LL) soft and collinear photon emissions. 

To consistently combine the LL exponentiation with the NLO calculation, the differential cross section is formulated through the following master formula:
\begin{equation}
d\sigma_{\text{NLOPS}} = \sum_{n=1}^{\infty} \Pi(\varepsilon, \{p\}) F_{\text{SV}} \frac{1}{n!} |M_n^J|^2 d\Phi_n(\{p\}, \{k\})\,\,,
\label{eq:MF}
\end{equation}
where $d\Phi_n(\{p\}, \{k\})$ represents the multi-body phase space for $n$ final-state photons.

The Sudakov form factor $\Pi(\varepsilon, \{p\})$ is defined as 
    {\footnotesize \begin{equation}
    \Pi (\varepsilon,\{p\} ) \, = \, {\rm exp} \left\{ - \frac{\alpha}{ \pi} \,\int 
    {\rmd} \Omega_{k} \, {\cal I}\left(k,\left\{p\right\}\right)\left[ \int_0^{1-\varepsilon} {\rmd} z \, P_r(z)+ \int_0^{1-\varepsilon} \rmd z \, P_f(z)\right]\right\} \quad
\begin{array}{ll}
&\text{$r=f$ for muons}\\
&\text{$r=s$ for pions}
\end{array}\,,
    \label{eq:SFF}
\end{equation}}
and it represents the probability of \textit{non-resolved} emission, $i.e.$ a real (soft) photon with energy less than $\varepsilon\sqrt{s}/2$, with $\varepsilon\ll 1$, or a virtual photon. The non-infrared eikonal function ${\cal I}\left(k,\left\{p\right\}\right)$ is defined as
\begin{equation}
  \mathcal{I}\left(k,\left\{p\right\}\right)=  -\sum_{i,j=1}^4 \mathcal{I}_{ij}\left(k,\left\{p\right\}\right)=- \sum_{i,j=1}^4 \eta_i\eta_j \frac{\left(p_i\cdot p_j\right)}{\left(p_i\cdot k\right)\left(p_j\cdot k\right)}k_0^{2}\,,
  \label{eq:eik}
\end{equation}
and $P(z)$ is the Altarelli-Parisi unregularised splitting function for the $p\to p\,\gamma$ branching in massless approximation, with $p=f,s$. 
Crucially, the dependence on the soft slicing parameter $\varepsilon$ cancels out completely between the soft-virtual contribution and real emission, rendering the physical cross section independent of $\varepsilon$.

The matrix elements $M_n^J$ describe $n$-photon emission: for $n = 1$ and $n = 2$, they correspond to the exact amplitudes  for $e^+e^- \to X^+X^-\gamma$ and $e^+e^- \to X^+X^-\gamma\gamma$, respectively, whereas for $n \ge 3$ they reduce to the leading-logarithmic approximation built on top of the $2\gamma$ calculation. These quantities naturally incorporate the running of the fine-structure constant $\alpha(q^2)$ in the muonic channel and the pion form factor $F_\pi(q^2)$ in the hadronic case, evaluated at the appropriate virtualities. 

Finally, $F_{\text{SV}}$ denotes the soft-virtual factor, introduced to reproduce the NLO virtual and soft-photon corrections, thereby ensuring full matching with the $\mathcal{O}(\alpha)$ result.

\section{Structure-Dependent Corrections}
In standard implementations, the pion-photon interaction in the calculation of final-state radiation (FSR) and initial-final state interference (IFI) to $\pi^+\pi^-\gamma$ production is traditionally treated according to $F \times \text{sQED}$. In this model, the point-like sQED amplitudes are multiplied by an overall pion form factor, which is evaluated at an appropriate virtuality ensuring the cancellation of infrared (IR) divergences. Consequently, the composite, non-perturbative structure of the pion is neglected in the calculation of NLO virtual corrections beyond the IR limit. However, it was recently emphasised that incorporating the non-perturbative structure of the pion into one-loop computations is essential for obtaining sensible predictions for various observables of experimental interest~\cite{Ignatov:2022iou,Colangelo:2022lzg,Budassi:2024whw,Gurgone:2025cci,Fang:2025mhn,Colangelo:2025ivq,Colangelo:2025iad,Monnard:2021pvm,Flores-Baez:2025nra}. One way to introduce the pion form factor into loop integrals is the GVMD approach\footnote{An alternative method available in the literature is the $F\text{sQED}$ framework~\cite{Colangelo:2022lzg,Budassi:2024whw,Gurgone:2025cci,Colangelo:2025ivq,Fang:2025mhn,Monnard:2021pvm}, which is based on a dispersive representation of the pion form factor.}, used in~\cite{Ignatov:2022iou,Budassi:2024whw} for $\pi^+\pi^-$ production and applied also to $\pi^+\pi^-\gamma$ production by in~\cite{CarloniCalame:2026hhy,PetitRosas:2026iuq}. In this framework, the pion form factor is approximated as a sum of a finite number $n_r$ of Breit-Wigner (BW) functions:
\begin{equation}
F_{\pi}^{\text{BW}}(q^2) = \sum_{v=1}^{n_r} F_{\pi,v}^{\text{BW}}(q^2) = \frac{1}{c_t} \sum_{v=1}^{n_r} c_v \frac{\Lambda_v^2}{\Lambda_v^2 - q^2}
\end{equation}
where $\Lambda_v^2 = m_v^2 - i m_v \Gamma_v$ and $c_v = |c_v| e^{i\phi_v}$. The division by $c_t = \sum_{v=1}^{n_r} c_v$ ensures the normalisation condition $F_{\pi}^{\text{BW}}(0) = 1$. In this framework, each form factor term $F_{\pi,v}^{\text{BW}}(q^2)$ corresponds to the propagator of a vector meson $v$ with mass $m_v$ and width $\Gamma_v$, multiplied by a complex coupling $c_v$. The pion form factor is inserted into the amplitudes by modifying each sQED vertex, preserving gauge invariance. Furthermore, since each contribution $F_{\pi,v}^{\text{BW}}(q^2)$ has a propagator-like structure, the virtual amplitudes can be computed using standard loop techniques. 

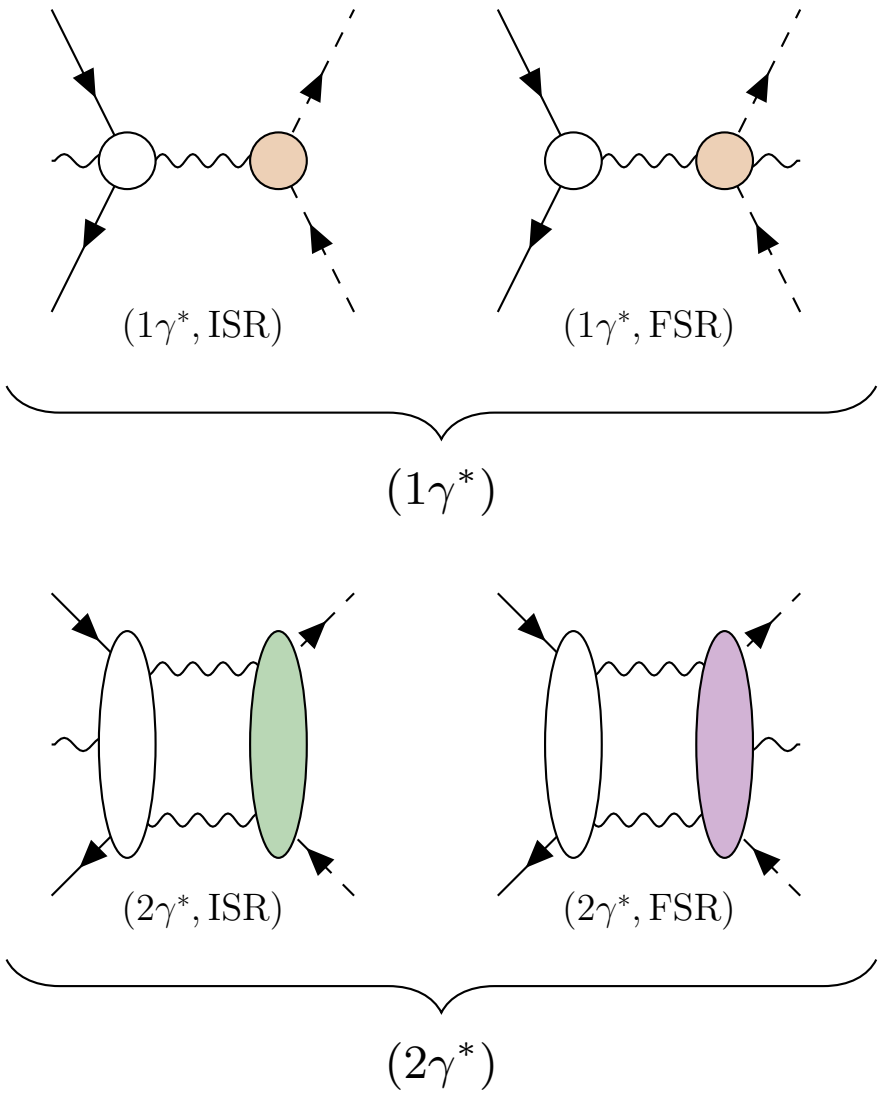
\begin{figure}
\begin{minipage}{0.3\textwidth}
\,\,
\end{minipage}
\begin{minipage}{0.2\textwidth}
\begin{tikzpicture}[scale=0.5, transform shape]
\begin{feynman}[baseline=(a.b),small]
    \vertex (a) at (-2, -2) ;
    \vertex (b) at (-1, -1) ;
    \vertex (u) at (-1, 0) ;
    \vertex (p) at (-2, 0) ;
    \vertex (c) at (-1, 1) ;
    \vertex (d) at (-2, 2) ;
    \vertex [dot] (e) at (2, -2) ;
    \vertex (f) at (1, -1) ;
    \vertex (g) at (1, 0) ;
    \vertex [dot] (h) at (2, 2) ;
    \vertex (y) at (0, 2) ;
    \vertex (r) at (0, -2.2) {{\Large{\text{$(1\gamma^*,{\rm ISR})$}}}};
    \diagram* {
      (d) -- [fermion]  (u) -- [fermion] (a),
      (e) -- [charged scalar] (g) -- [charged scalar] (h),
      (g) -- [photon] (u),
      (p) -- [photon]  (u),
    };
\end{feynman}

\begin{scope}
\node[draw=black, circle, fill=white, minimum width=0.75cm, minimum height=0.75cm, xshift=-1cm] {};
\node[draw=black, circle, fill=1gISRlight, minimum width=0.75cm, minimum height=0.75cm, xshift=1cm] {};
\end{scope}
\end{tikzpicture}
\end{minipage}%
\hspace{0.01\textwidth}
\begin{minipage}{0.2\textwidth}
\begin{tikzpicture}[scale=0.5, transform shape]
\begin{feynman}[baseline=(a.b),small]
    \vertex (a) at (-2, -2) ;
    \vertex (b) at (-1, -1) ;
    \vertex (u) at (-1, 0) ;
    \vertex (p) at (-2, 0) ;
    \vertex (c) at (-1, 1) ;
    \vertex (d) at (-2, 2) ;
    \vertex [dot] (e) at (2, -2) ;
    \vertex (f) at (1, -1) ;
    \vertex (g) at (1, 0) ;
    \vertex [dot] (h) at (2, 2) ;
    \vertex (y) at (2,0) ;
    \vertex (r) at (0, -2.2) {{\Large{\text{$(1\gamma^*,{\rm FSR})$}}}};
    
    \diagram* {
      (d) -- [fermion]  (u) -- [fermion] (a),
      (e) -- [charged scalar] (g) -- [charged scalar] (h),
      (g) -- [photon] (u),
      (y) -- [photon]  (g),
    };
\end{feynman}

\begin{scope}
\node[draw=black, circle, fill=white, minimum width=0.75cm, minimum height=0.75cm, xshift=-1cm] {};
\node[draw=black, circle, fill=1gISRlight, minimum width=0.75cm, minimum height=0.75cm, xshift=1cm] {};
\end{scope}
\end{tikzpicture}
\end{minipage}%

\begin{center}
\vspace{-3mm}
\begin{tikzpicture}
\node (A) at (0,0) {};
\node (B) at (6,0) {}; 

\draw[decorate, decoration={brace, mirror, amplitude=10pt}]
(A) -- (B)
node[midway, below=12pt] {{\small{\text{$(1\gamma^*)$}}}};
\end{tikzpicture}
\end{center}
\begin{minipage}{0.3\textwidth}
\,\,
\end{minipage}
\begin{minipage}{0.2\textwidth}
\begin{tikzpicture}[scale=0.5, transform shape]
\begin{feynman}[baseline=(a.b),small]
    \vertex (a) at (-2, -2) ;
    \vertex (b) at (-1, -1) ;
    \vertex (u) at (-1, 0) ;
    \vertex (p) at (-2, 0) ;
    \vertex (c) at (-1, 1) ;
    \vertex (d) at (-2, 2) ;
    \vertex [dot] (e) at (2, -2) ;
    \vertex (f) at (1, -1) ;
    \vertex (g) at (1, 1) ;
    \vertex [dot] (h) at (2, 2) ;
    \vertex (y) at (0, -2.2) {{\Large{\text{$(2\gamma^*,{\rm ISR})$}}}};

    \diagram* {
      (d) -- [fermion] (c) -- [fermion] (u) -- [fermion] (b) -- [fermion] (a),
      (e) -- [charged scalar] (f) -- [charged scalar] (g) -- [charged scalar] (h),
      (g) -- [photon] (c),
      (b) -- [photon] (f),
      (p) -- [photon] (u),
    };
\end{feynman}

\begin{scope}
\node[draw=black, ellipse, minimum width=0.75cm, minimum height=3cm, xshift=-1cm, fill=white] {};
\node[draw=black, ellipse, minimum width=0.75cm, minimum height=3cm, xshift=1cm, fill=2gISRlight] {};
\end{scope}
\end{tikzpicture}
\end{minipage}%
\hspace{0.01\textwidth}
\begin{minipage}{0.2\textwidth}
\begin{tikzpicture}[scale=0.5, transform shape]
\begin{feynman}[baseline=(a.b),small]
    \vertex (a) at (-2, -2) ;
    \vertex (b) at (-1, -1) ;
    \vertex (u) at (1, 0) ;
    \vertex (p) at (2, 0) ;
    \vertex (c) at (-1, 1) ;
    \vertex (d) at (-2, 2) ;
    \vertex [dot] (e) at (2, -2) ;
    \vertex (f) at (1, -1) ;
    \vertex (g) at (1, 1) ;
    \vertex [dot] (h) at (2, 2) ;
    \vertex (y) at (0, -2.2) ;
    \vertex (y) at (0, -2.2) {\Large{\text{$(2\gamma^*,{\rm FSR})$}}};
    
    \diagram* {
      (d) -- [fermion] (c)-- [fermion] (b) -- [fermion] (a),
      (e) -- [charged scalar] (f) -- [charged scalar] (g) -- [charged scalar] (h),
      (g) -- [photon] (c),
      (b) -- [photon] (f),
      (p) -- [photon] (u),
    };
\end{feynman}

\begin{scope}
\node[draw=black, ellipse, minimum width=0.75cm, minimum height=3cm, xshift=1cm, fill=2gFSRlight] {};
\node[draw=black, ellipse, minimum width=0.75cm, minimum height=3cm, xshift=-1cm, fill=white] {};
\end{scope}
\end{tikzpicture}
\end{minipage}%
\begin{center}
\vspace{-3mm}
\begin{tikzpicture}
\node (A) at (0,0) {};
\node (B) at (6,0) {}; 

\draw[decorate, decoration={brace, mirror, amplitude=10pt}]
(A) -- (B)
node[midway, below=12pt] {{\small{\text{$(2\gamma^*)$}}}};
\end{tikzpicture}
\end{center}
\vspace{-4mm}
\caption{Topologies involved in the calculation of 
the structure-dependent corrections to $e^+e^-\to\pi^+\pi^-\gamma$. $1\gamma^*$ and $2\gamma^*$ refer to the number of virtual photons connecting initial-state and final-state charged legs, while ISR and FSR are related to the signal photon.}
\label{fig:topologies}
\end{figure}

When applying this method to $e^+e^-\to\pi^+\pi^-\gamma$, the four topologies shown in Fig.~\ref{fig:topologies} contribute. While in a general framework the white and coloured blobs embed all possible structure-dependent effects and higher-order tensor structures, in our calculation they are consistently evaluated up to terms of $ \mathcal{O}(\alpha)$. Following the discussion in~\cite{Aliberti:2024fpq}, computing these structure-dependent NLO corrections for radiative return requires the matrix elements for the sub-processes $\gamma^* \gamma^* \to \pi^+\pi^-$ ($2\gamma^*,\text{ISR}$), representing the pion Compton tensor, and $\gamma^* \gamma^* \to \pi^+\pi^-\gamma$ ($2\gamma^*,\text{FSR}$). Furthermore, $\mathcal{O}(\alpha)$ corrections to both the pion form factor ($1\gamma^*,\text{ISR}$) and the Compton tensor ($1\gamma^*,\text{FSR}$) are fully taken into account.
Since the $\gamma^* \gamma^* \to \pi^+\pi^-$ and $\gamma^* \to \pi^+\pi^-$ sub-processes already appear in the radiative corrections to two-pion production, where the GVMD model shows good agreement with dispersive methods~\cite{Colangelo:2022lzg,Budassi:2024whw}, we can reasonably expect the GVMD approach to maintain a similar level of accuracy for the ($1\gamma^*,{\rm ISR}$) topology. Conversely, the reliability of the GVMD framework for the ($2\gamma^*,{\rm ISR}$) subset might be affected by an additional momentum scale in the pentagon loop integrals, which could enhance unphysical sub-threshold imaginary parts. Nonetheless, we pragmatically assume that GVMD provides a valid approximation for these terms. Regarding the radiative corrections to $\gamma^* \to \pi^+\pi^-\gamma$ and the $\gamma^* \gamma^* \to \pi^+\pi^-\gamma$ sub-process, rigorous dispersive analyses are currently still under development~\cite{Aliberti:2024fpq,Hoferichter_Liverpool2025,Kaziukenas_Liverpool2025,Hof_turin}. Consequently, we extend our assumption to these topologies as well, treating GVMD as an adequate framework for evaluating the structure-dependent corrections to radiative two-pion production.
\section{Phenomenological Results}

While the global impact of HO radiative corrections and structure-dependent effects has been systematically analyzed across several experimental configurations, from $\phi$- to $B$-factories~\cite{Budassi:2026lmr,CarloniCalame:2026hhy}, we focus specifically on the \text{KLOEI} Large-Angle (LA) setup at a center-of-mass energy of $\sqrt{s} = 1.02$~GeV as defined in~\cite{Aliberti:2024fpq}.

Within the standard $F \times \text{sQED}$, the primary observables of experimental interest are the invariant mass distributions for both muon and pion pairs, namely $M_{\mu\mu}$ and $M_{\pi\pi}$. To quantify the impact of radiative corrections in this context, we introduce the NLO and HO relative correction factors, defined respectively as 
{\small \begin{equation}
K_{\text{NLO}} = \frac{d\sigma_{\text{NLO}} - d\sigma_{\text{LO}}}{d\sigma_{\text{LO}}}\qquad\qquad K_{\text{HO}} = \frac{d\sigma_{\text{NLOPS}} - d\sigma_{\text{NLO}}}{d\sigma_{\text{LO}}}\qquad.
\label{eq:kfactors}
\end{equation}}

\begin{figure}[htbp]
    \centering
    \begin{minipage}{0.42\textwidth}
        \centering
        \includegraphics[width=\textwidth]{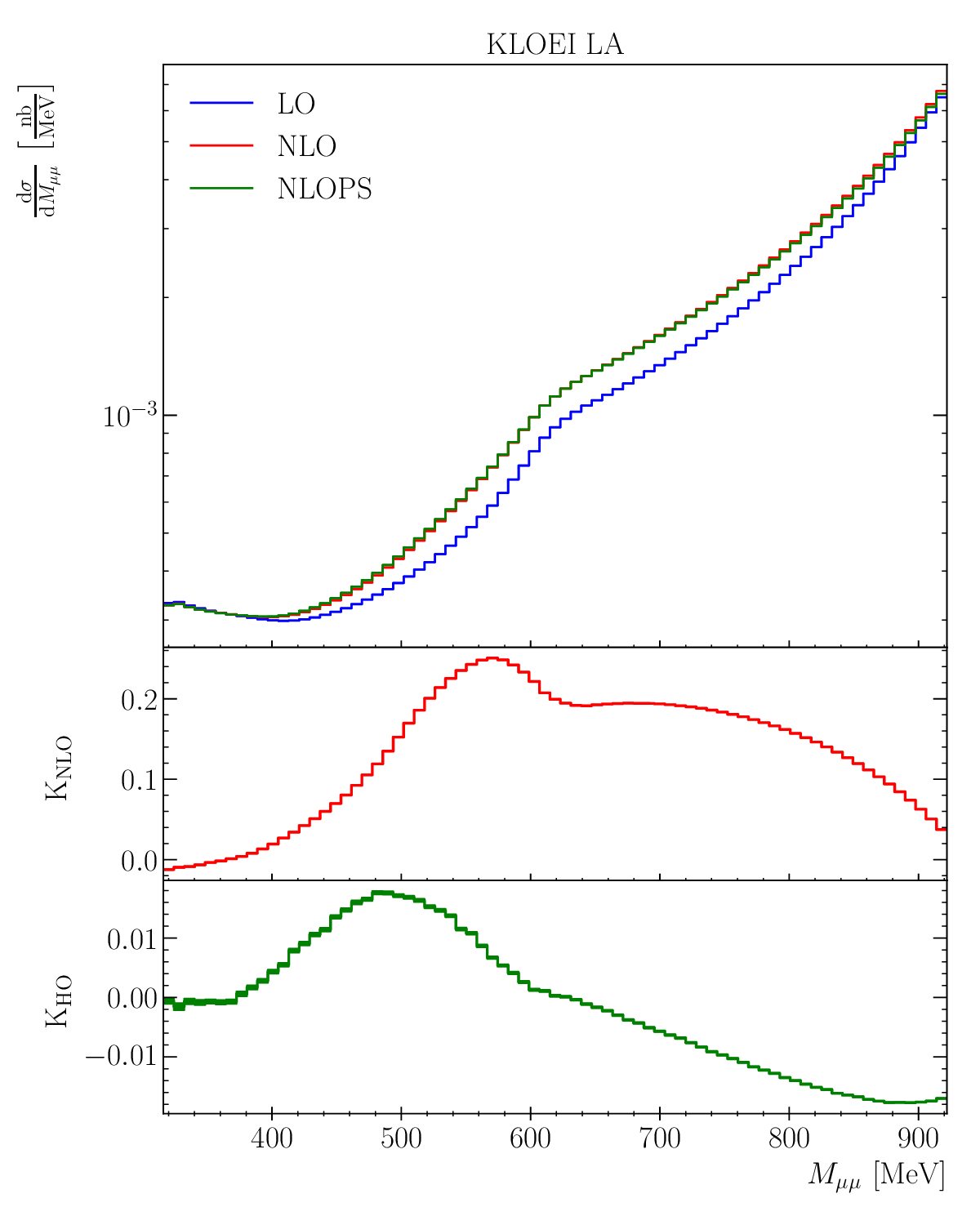} 
    \end{minipage}\hfill
   \begin{minipage}{0.42\textwidth}
        \centering
        \includegraphics[width=\textwidth]{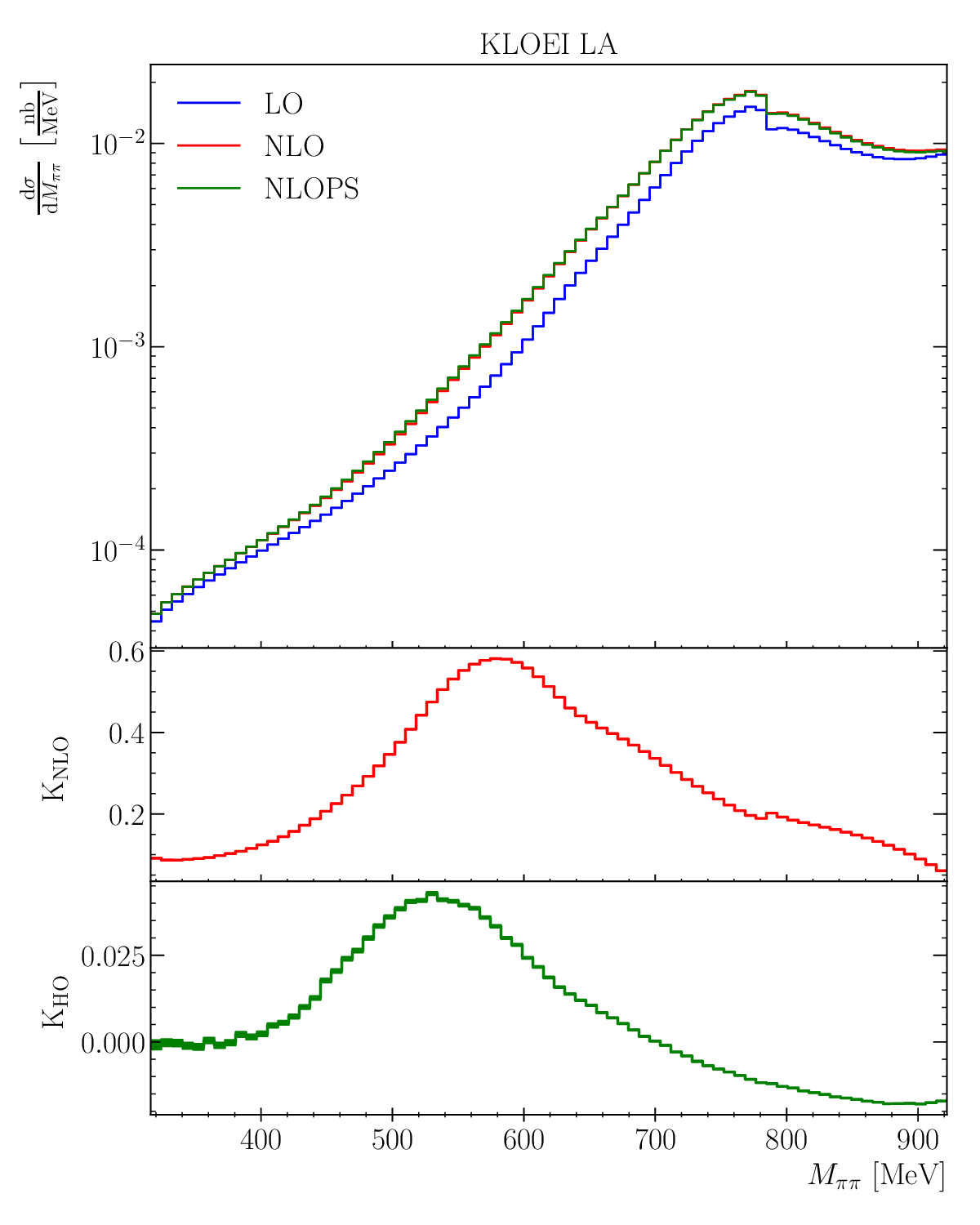} 
    \end{minipage}
    \caption{Differential cross section for the $e^+e^-\to\mu^+\mu^-\gamma$ and $e^+e^-\to\pi^+\pi^-\gamma$ processes as a function of the respective invariant mass of the produced pair ($M_{\mu\mu}$ and $M_{\pi\pi}$). The curves compare various radiative correction approximations within the KLOEI-LA scenario. The quantities $K_{\rm HO}$ and $K_{\rm NLO}$ are defined in Eq.~(\ref{eq:kfactors}). The shaded area represents the $1\sigma$ statistical MC uncertainty.}
    \label{fig:ftimesqed}
\end{figure}

As shown in Fig.~\ref{fig:ftimesqed}, NLO and HO radiative corrections significantly impact the differential cross section as a function of the invariant mass $M_{XX}$ ($X = \mu, \pi$), with NLO effects altering both observables at the 10\% level overall. In the dimuon channel, multi-photon emission modifies the high invariant-mass region at the percent level, reaching roughly 1\% near the $\rho$ region. For the dipion case, these higher-order contributions account for about 3\% below the $\rho$ peak and 1\% on top of the resonance.

Furthermore, to estimate the systematic uncertainty associated with the $F\times \mathrm{sQED}$ approximation, we inspect the relative NLO GVMD correction factor for the subsets introduced in Fig.~\ref{fig:topologies}, defined as
{\small\begin{equation}
K_{\mathrm{GVMD}}^i = \frac{d\sigma^i_{\mathrm{GVMD}} - d\sigma_{F\times\mathrm{sQED}}}{d\sigma_{F\times\mathrm{sQED}}}~,
\label{eq:kfactorgvmd}
\end{equation}}
where $i \in \{\mathrm{full}, (1\gamma^*), (2\gamma^*,\mathrm{ISR}), (2\gamma^*,\mathrm{FSR})\}$, with $i = \mathrm{full}$ denoting the complete correction.

\begin{figure}[htbp]
    \centering    
    \begin{minipage}[b]{0.42\textwidth}
        \centering
        \includegraphics[width=\linewidth]{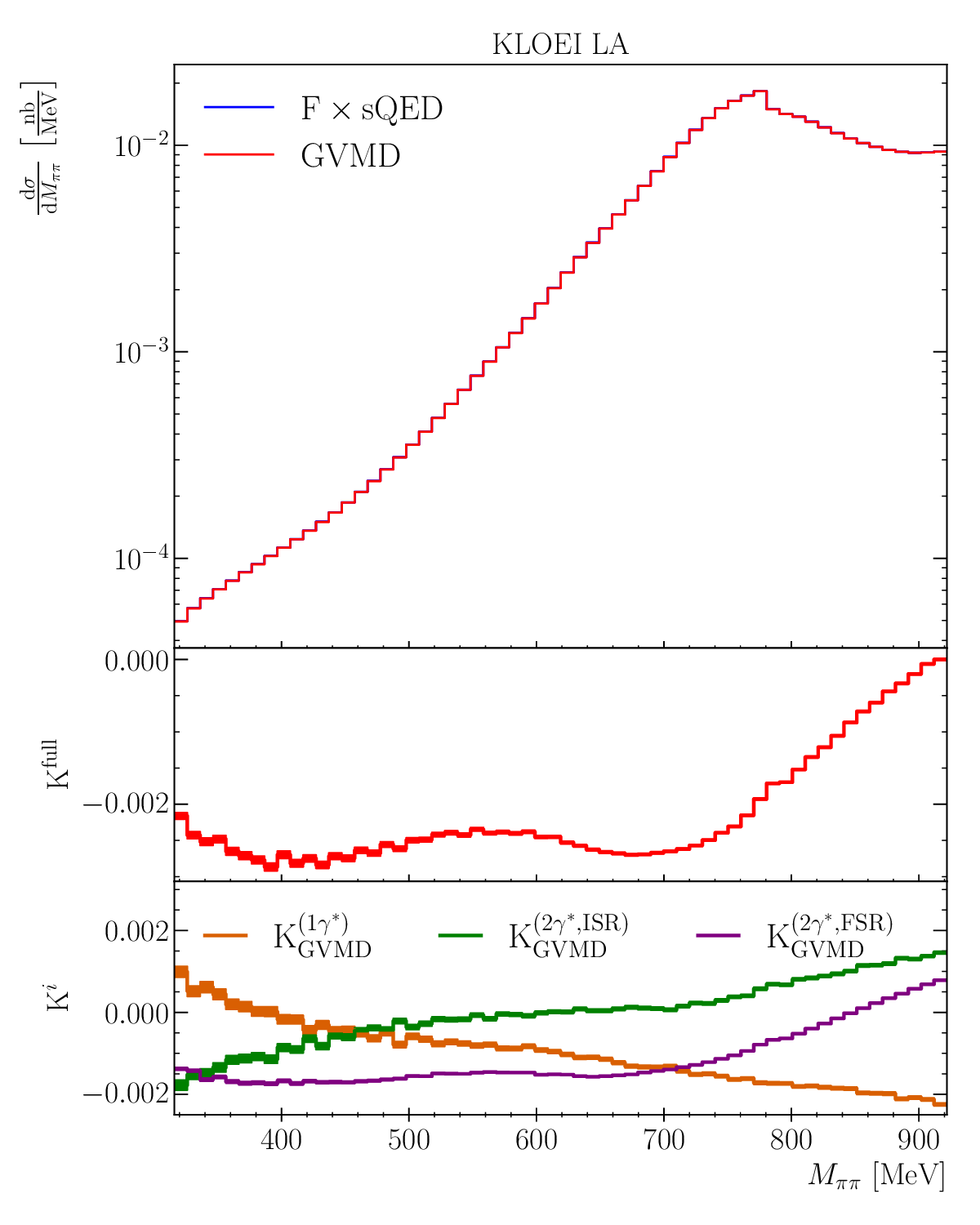} 
    \end{minipage}
    \hfill
    \begin{minipage}[b]{0.42\textwidth}
        \centering
        \includegraphics[width=\linewidth]{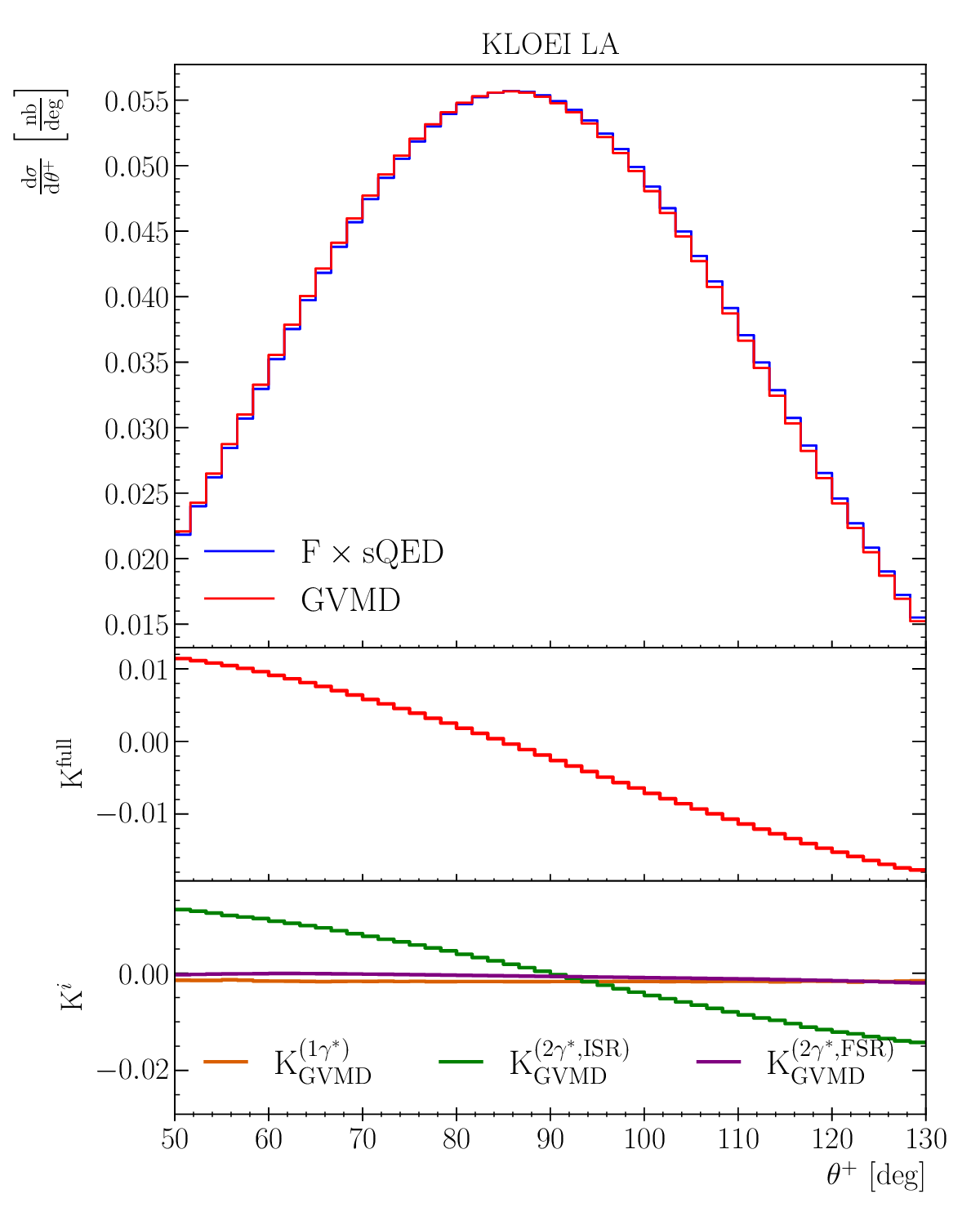} 
    \end{minipage}   
    \caption{The differential cross section of the $e^+e^-\to\pi^+\pi^-\gamma$ process as a function of the invariant mass $M_{\pi\pi}$ (left panel) and of the $\pi^+$ polar angle in the KLOEI-LA scenario with the 
    F$\times$sQED and GVMD approaches. The ${\rm K}^i_{\rm GVMD}$ factors shown in the lower panels are defined in 
    Eq.~\eqref{eq:kfactorgvmd}.}
    \label{fig:gvmd}
\end{figure}

As shown in Fig.~\ref{fig:gvmd}, the differential distribution $d\sigma/d M_{\pi\pi}$ displays corrections of the order of a few per mille, with an almost flat relative behaviour. Crucially, the large-angle photon acceptance causes all virtual topologies to contribute with a comparable magnitude to the full correction. On the other hand, the structure-dependent effects on $d\sigma/d\theta_+$ are significantly larger. In this case, the GVMD predictions deviate from the $F \times \mathrm{sQED}$ approach at the percent level, showing a correction strongly dominated by the Compton tensor topology associated with the $(2\gamma^*, \text{ISR})$ subset. This behaviour arises because the $(2\gamma^*, \text{ISR})$ diagrams contribute asymmetrically to $d\sigma/d\theta_+$ when interfered with the leading-order ISR, receiving a resonance enhancement proportional to $|F_\pi(M_{\pi\pi}^2)|^2$ around $M_{\pi\pi} \simeq m_\rho$.
\section{Conclusions}

In this work, we presented the recent developments of the \texttt{BabaYaga@NLO} event generator, aimed at providing high-precision theoretical predictions for the radiative return processes $e^+e^- \to \pi^+\pi^-\gamma$ and $e^+e^- \to \mu^+\mu^-\gamma$. 
Our phenomenological analysis, focused on the \text{KLOEI} Large-Angle configuration, demonstrates that higher-order QED corrections beyond NLO are phenomenologically relevant, modifying the invariant mass distributions at the percent level. Furthermore, the inclusion of structure-dependent corrections through the GVMD approach reveals that the standard factorised $F \times \text{sQED}$ approximation is insufficient for precision measurements of angular observables.

In summary, the simultaneous inclusion of exact multi-photon resummation and structure-dependent corrections is mandatory to control theoretical systematics at the per-mille in radiative-return analyses.
\acknowledgments
The author thanks Ettore Budassi, Carlo M. Carloni Calame, Andrea
Gurgone, Guido Montagna, Mauro Moretti, Oreste Nicrosini, Fulvio Piccinini and F.P. Ucci for
fruitful collaboration

\end{document}